\documentclass[a4paper,11pt]{article}

\usepackage{pos}
\usepackage{microtype}
\usepackage{siunitx}
\usepackage{placeins}
\usepackage{booktabs}
\usepackage{array}
\usepackage{xspace}
\usepackage[mathlines]{lineno}

\newif\ifreview
\reviewfalse

\graphicspath{{figures/}}
\newcolumntype{L}[1]{>{\raggedright\arraybackslash}p{#1}}

\newcommand{\nue}{\ensuremath{\nu_e}\xspace}
\newcommand{\numu}{\ensuremath{\nu_\mu}\xspace}
\newcommand{\nutau}{\ensuremath{\nu_\tau}\xspace}

\title{Identification of Astrophysical Tau Neutrinos and
Neutrino Flavor Measurement with $13$ Years of IceCube Cascade Data}
\ShortTitle{Astrophysical tau neutrinos and flavor with IceCube}

\author*[a]{Zheyang Chen}
\author[a]{Zelong Zhang}
\author[a]{Joanna Kiryluk}
\onbehalf*{on behalf of the IceCube Collaboration$^\dagger$}
\affiliation[a]{Department of Physics and Astronomy, Stony Brook University}
\emailAdd{zheyang.chen@stonybrook.edu}
\notes{\note[$\dagger$]{Full author list:
\url{https://icecube.wisc.edu/collaboration/authors/}.
IceCube: \url{https://icecube.wisc.edu/}.}}

\abstract{%
\ifreview\internallinenumbers\fi
IceCube, the world's largest neutrino observatory, has been continuously
collecting data since its completion in 2011. We present preliminary results
on the diffuse astrophysical neutrino flavor composition using $13$ years of
IceCube double cascade data, combined with $8.2$ years of through-going tracks and $10.5$
years of single cascades.
The analysis aims to tag tau neutrino (\nutau)
charged-current interactions by exploiting the characteristic double-cascade
topology arising from tau production and decay in cascade events. By applying
optimized quality cuts and Boosted Decision Trees, the muon- and
electron-neutrino backgrounds of atmospheric and astrophysical origin in the pre-filtered contained cascade sample are
significantly reduced, achieving an expected \nutau purity of 90\% in the final
candidate sample. Using updated optical ice models in the simulation and
reconstruction framework, we achieve a \SI{2}{m} resolution for tau decay
length in candidate double-cascade events with decay lengths greater than
\SI{10}{m} and reconstructed total energies above \SI{30}{TeV}. We identify six
\nutau candidates in $13$ years of double cascade data, in agreement with Monte Carlo
simulations. Two of them were previously identified in other IceCube tau
neutrino searches.
Our results strengthen constraints on the
\nutau component at Earth and provide insight into astrophysical neutrino
production mechanisms.
\par}

\FullConference{International Symposium on Very High Energy Cosmic Ray Interactions (ISVHECRI2026)\\
5-10 July, 2026\\
Lecce, Italy\\}

\begin{document}
\maketitle
\ifreview\linenumbers\fi

\section{Introduction}
\label{sec:introduction}

IceCube instruments a cubic kilometer of Antarctic ice at the South Pole with
5160 digital optical modules (DOMs) on 86 strings, which record the Cherenkov
light of charged particles produced in neutrino interactions
\cite{Aartsen2017Instrumentation}. Neutral-current (NC) interactions of all
flavors and charged-current (CC) \nue interactions produce cascades, while CC
\numu interactions produce tracks, accompanied by a cascade when the
interaction occurs inside the detector. A CC \nutau interaction can produce
two cascades, one at the interaction vertex and one at the location of tau decay.

IceCube discovered a diffuse flux of astrophysical neutrinos
\cite{Aartsen2013Evidence,Aartsen2014Observation}. Its spectrum is commonly described by a single power law (SPL);  
however, recent IceCube analyses show a statistical preference for a broken power law (BPL) with a softening around tens of TeV \cite{Chen2025CascadeTau,Abbasi2026SpectralBreak}. The flavor composition
carries further information: oscillations over cosmic baselines turn the
$(1:2:0)_{\mathrm S}$ composition expected from pion decay into approximately
$(1:1:1)_\oplus$ at Earth, while "muon-damped" pion decay in strong magnetic fields or neutron decay yield different neutrino flavor compositions 
\cite{KashtiWaxman2005Flavor,BustamanteBeacomWinter2015Flavor,Barger2014Glashow}.
Because CC \nue and \nutau interactions both produce cascades, identifying
\nutau is necessary to separate these flavors and thus to test flavor mixing over
cosmic baselines. Relativistic time dilation gives a mean tau decay length of
$L_\tau\simeq\SI{49}{m}\,(E_\tau/\SI{1}{PeV})$.
About 83\% of tau decays produce a visible second cascade via hadronic decays or leptonic decays to an (anti-)electron 
\cite{Navas2024PDG}. 
Low energy \nutau events with short tau decay lengths are unresolved in IceCube, leading to a single cascade event signature,  
while background single-cascade and starting-track events can mimic the double-cascade topology. 
Previous IceCube flavor studies used tracks and
single cascades \cite{Aartsen2015FlavorRatio}, explicit double-cascade reconstruction
in high-energy starting events (HESE) \cite{Abbasi2022TauCandidates}, and
machine-learning-based tau identification \cite{Abbasi2024SevenTau,PRL2026}. 
Here we summarize the preliminary results presented at ISVHECRI 2026: we apply the
double-cascade selection introduced in~\cite{Chen2025CascadeTau} to $13$
years of cascade data, present the six selected candidates, and combine them
with track and single-cascade samples~\cite{Abbasi2026CombinedFit} to measure the flavor composition.

\section{Double-cascade selection}
\label{sec:selection}

\paragraph{Preselection.}
The selection starts from the IceCube cascade sample
\cite{Aartsen2020Cascades,Chen2025CascadeTau,Abbasi2026CombinedFit}, extended to $13$ years of data between 2010 and 2023.
The double-cascade reconstruction algorithm Taupede fits two cascades along a common direction, using updated ice and
in-ice shower modeling \cite{Abbasi2024ShowerReconstruction}. Because this
reconstruction performs well for true decay lengths above about \SI{10}{m},
the preselection requires a reconstructed decay length between \SI{10}{m} and
\SI{400}{m}. It also requires an energy of the single-cascade (Monopod)
reconstruction above $10^{4.5}\,\mathrm{GeV}$ ($\approx\SI{30}{TeV}$), both
reconstructed vertices contained in the detector and outside the main dust layer,
and a minimum charge of $1{,}000$ photoelectrons (p.e.)  and reconstruction-quality criteria described in \cite{Chen2025CascadeTau}.

\paragraph{BDT selection.}
Two boosted decision trees (BDTs) enhance the \nutau purity, each trained
against a distinct background: BDT1 against single cascades, such as
all-flavor NC and CC \nue interactions, and BDT2 against starting tracks,
mainly from CC \numu interactions. Their inputs are reconstructed quantities
and likelihoods from the Monopod and Taupede fits, such as 
the likelihood difference between the two reconstruction hypotheses,
the Taupede fitted separation $L_\tau$ and the energy asymmetry $A_E=(E_1-E_2)/(E_1+E_2)$ between two cascades. 
The BDT thresholds
$s_{\mathrm{BDT1}}>0.45$ and $s_{\mathrm{BDT2}}>0.67$ were chosen to maximize
the \nutau selection efficiency at an expected \nutau purity of 90\%.

\begin{figure}[tbp]
  \begin{minipage}[t]{0.485\linewidth}
    \centering
    \includegraphics[width=\linewidth]{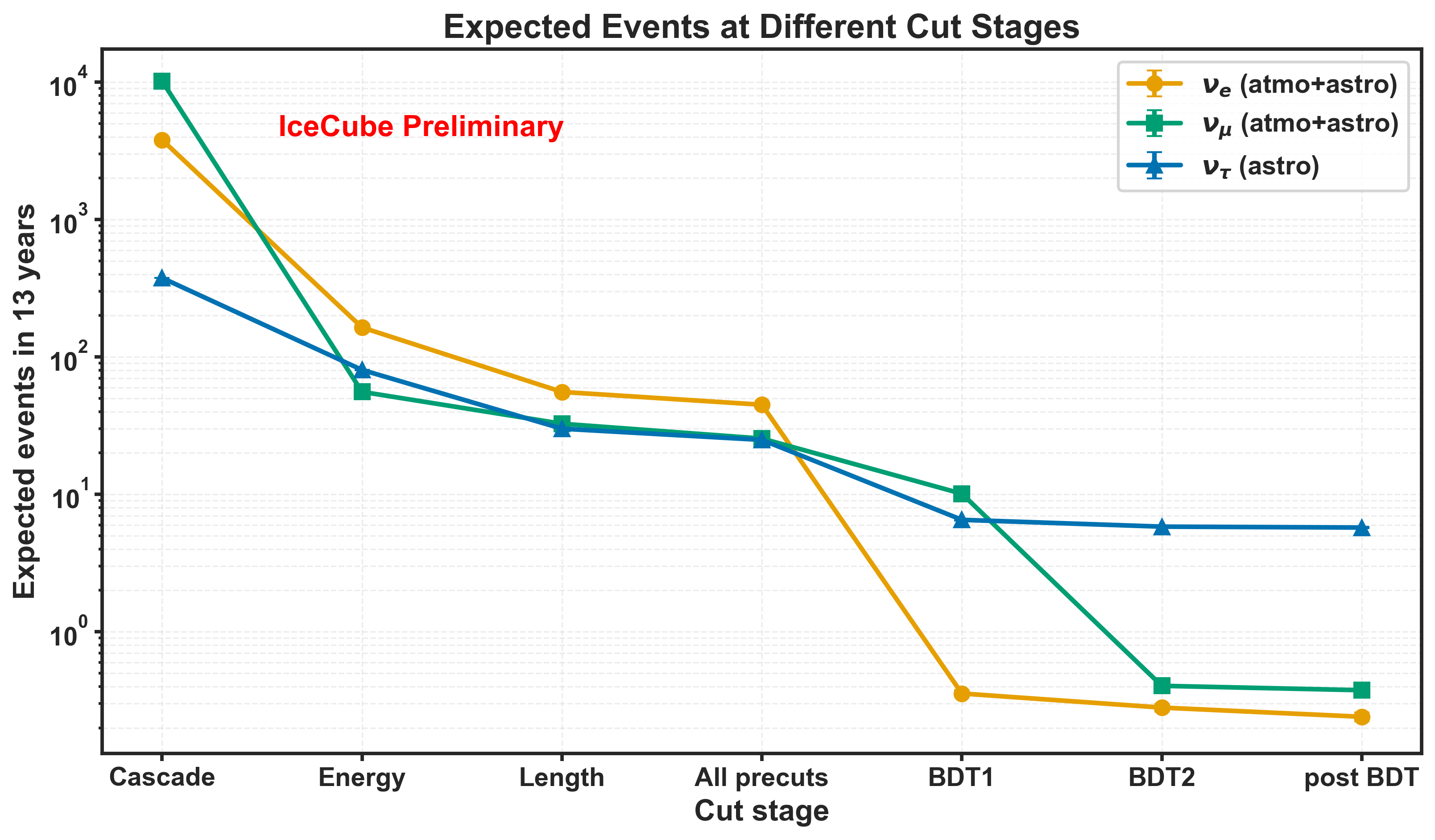}
    \caption{Expected number of events in $13$ years through successive cuts.
    The \nue and \numu curves include atmospheric and astrophysical
    contributions; the \nutau curve is astrophysical. Astrophysical
    components use the best-fit BPL spectrum obtained in this analysis, assuming equal
    flavor fluxes.}
    \label{fig:selection-cutflow}
  \end{minipage}\hfill
  \begin{minipage}[t]{0.485\linewidth}
    \centering
    \includegraphics[width=\linewidth]{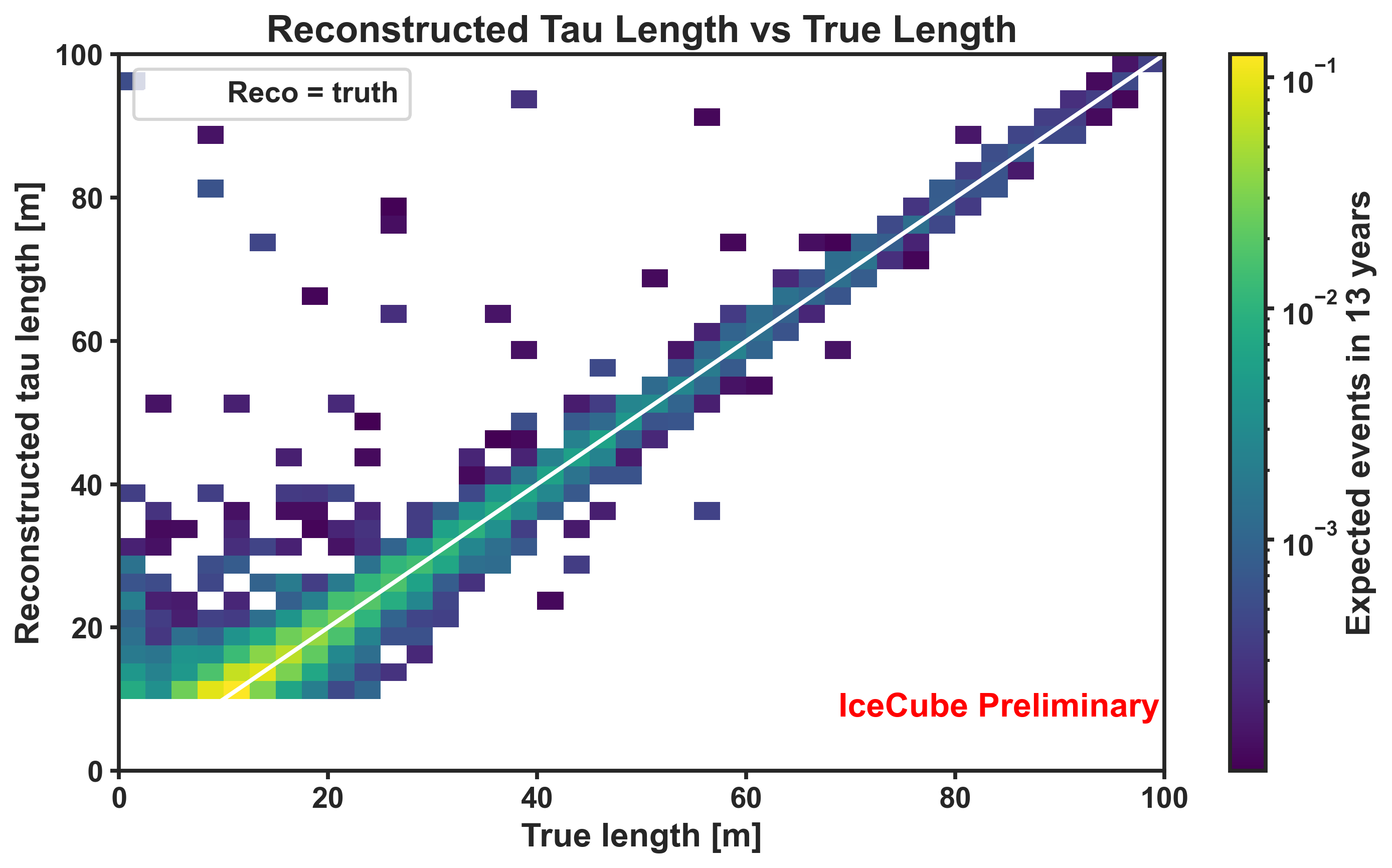}
    \caption{Reconstructed versus true tau decay length for selected
    simulated \nutau events. The color scale gives the expected number of events per bin in $13$ years. The white line denotes equality; migration from
    true lengths below \SI{10}{m} remains possible despite the
    reconstructed-length cut.}
    \label{fig:length-response}
  \end{minipage}
\end{figure}

\paragraph{Events passing all cuts.}
Finally, requirements on the product of the two scores, the second-cascade
energy, the energy asymmetry, and the ratios of reconstructed energy to
recorded charge remove residual background tails.
Figure~\ref{fig:selection-cutflow} shows the expected number of events through the
selection: BDT1 removes nearly all \nue events and BDT2 most of the remaining
\numu events. 
Together, the two BDT cuts reduce the preselected $\nu_\tau$ yield by about 78\%, compared with 99.4\% and 98.5\% for $\nu_e$ and $\nu_\mu$, respectively. The final sample
has an expected \nutau purity of about 90\%, a signal-to-background ratio of
about 9:1. The best-fit SPL spectrum from the 11-year single-cascade analysis
\cite{Chen2025CascadeTau} predicts about 0.6 selected events per year,
including signal and background.
Figures~\ref{fig:selection-cutflow} and~\ref{fig:candidate-distributions}a
instead use the best-fit BPL spectrum obtained in this analysis,
assuming equal flavor fluxes. All cuts were fixed before unblinding and were not retuned. Within the
common data-taking period, events selected as double cascades are removed from
the single-cascade sample, so the two cascade samples are mutually exclusive.

\paragraph{Reconstruction quality.}
The decay length $L_\tau$ and the energy asymmetry characterize a double
cascade. For selected \nutau events, the reconstructed decay length closely follows
the true value (Figure~\ref{fig:length-response}), with a $1\sigma$ (central
68\%) resolution of about \SI{2}{m}. Relative to the true visible energies,
the first-cascade energy has a median bias of $-1.5\%$ and a central 68\%
width of $\pm31.2\%$; for the second cascade, these are $+5.3\%$ and
$\pm9.9\%$.

\section{Unblinded double-cascade candidates}
\label{sec:candidates}

\begin{figure}[!t]
  \centering
  \begin{minipage}[t]{0.455\linewidth}
    \centering
    \includegraphics[width=\linewidth]{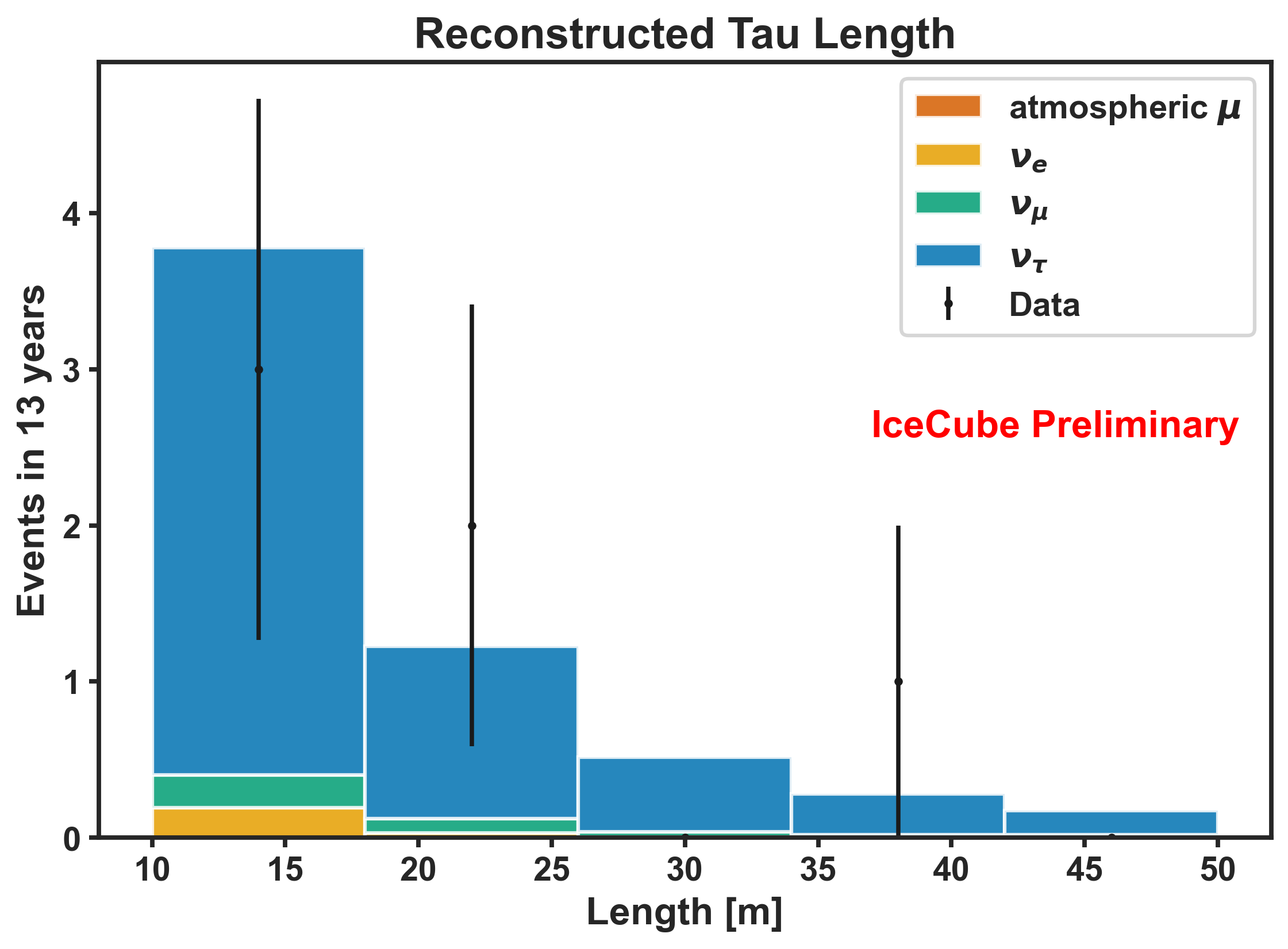}
    \par\small (a) Reconstructed tau decay length
  \end{minipage}\hfill
  \begin{minipage}[t]{0.485\linewidth}
    \centering
    \includegraphics[width=\linewidth]{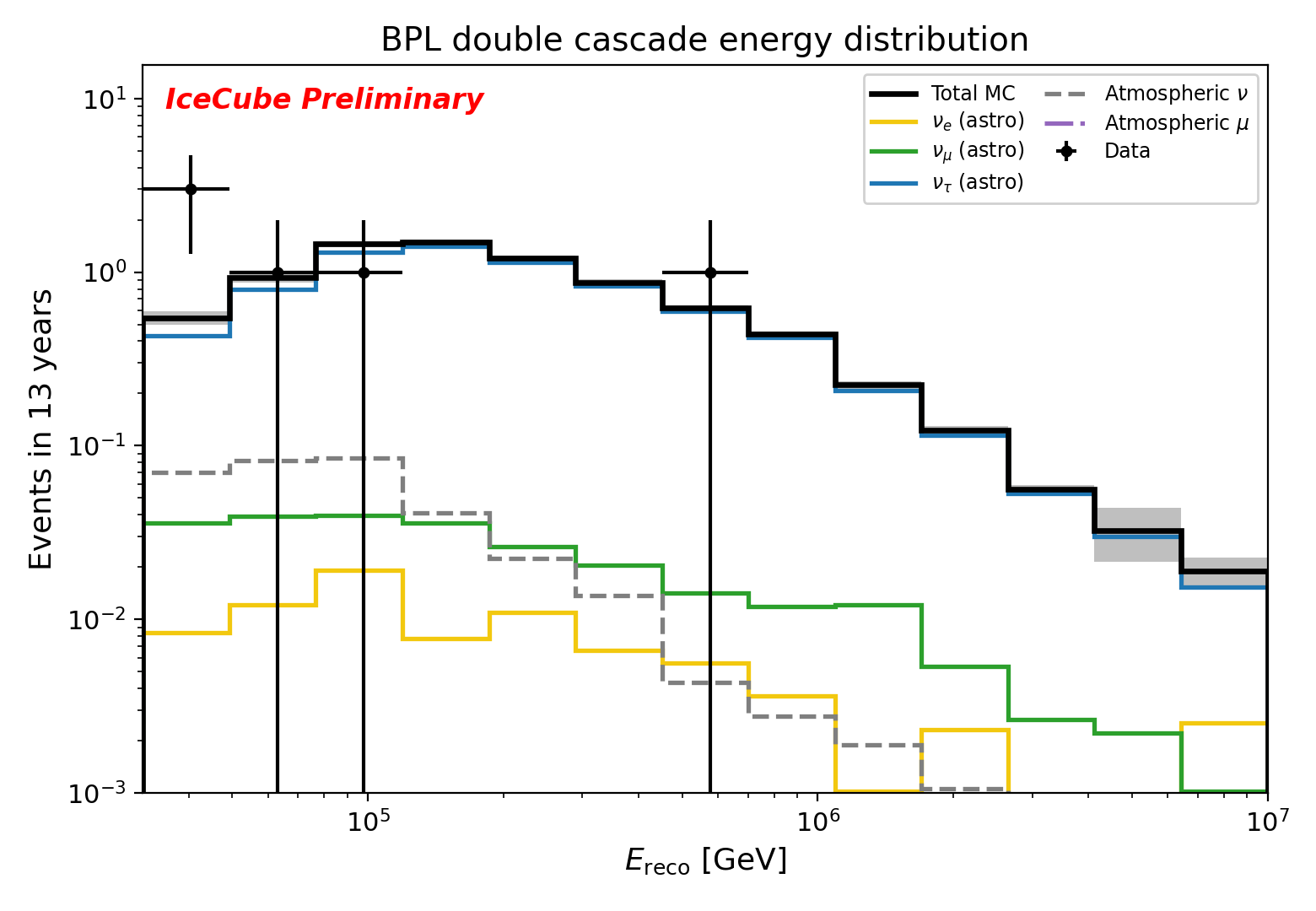}
    \par\small (b) Reconstructed Monopod energy
  \end{minipage}
  \caption{Distributions of the six selected double-cascade candidates
(black points), compared with simulated expectations for 13 years.
(a) Reconstructed tau decay length from Taupede, using the best-fit
BPL spectrum from this analysis with equal astrophysical flavor
fluxes and nominal atmospheric backgrounds.
(b) Reconstructed Monopod energy, using the full BPL best-fit
prediction, including fitted flavor ratios and nuisance parameters.
Colored histograms show the signal and background contributions.}
  \label{fig:candidate-distributions}
\end{figure}

Six double-cascade events are identified in 13 years of IceCube data,
consistent with total expectations of 7.5 and 5.5 events using the
cascade-analysis SPL and BPL spectra, respectively
\cite{Chen2025CascadeTau}. Their reconstructed
decay lengths range from \SI{13}{m} to \SI{41}{m} and their summed cascade
energies $E_1+E_2$ from \SI{35.6}{TeV} to \SI{789.2}{TeV}; consistent with
$L_\tau\propto E_\tau$, the longest decay length belongs to the most energetic
event. Figure~\ref{fig:candidate-distributions} compares the observed
decay-length and Monopod-energy distributions with the BPL predictions; like
the predicted events, most candidates lie at short decay lengths.

As a cross-check of the double-cascade sample, a fixed-parameter, one-sided Poisson counting
test~\cite{Navas2024PDG} compares the six observed events with the
expected non-\nutau contribution. The observation corresponds to
approximately $3.9\sigma$ for both SPL and BPL weighting against
the hypothesis of no astrophysical \nutau. This test does not
include uncertainties on the fit parameters and does not represent
the significance of the global flavor fit.

\begin{figure}[!t]
  \centering
  \begin{minipage}[t]{0.42\linewidth}
    \centering
    \includegraphics[width=\linewidth]{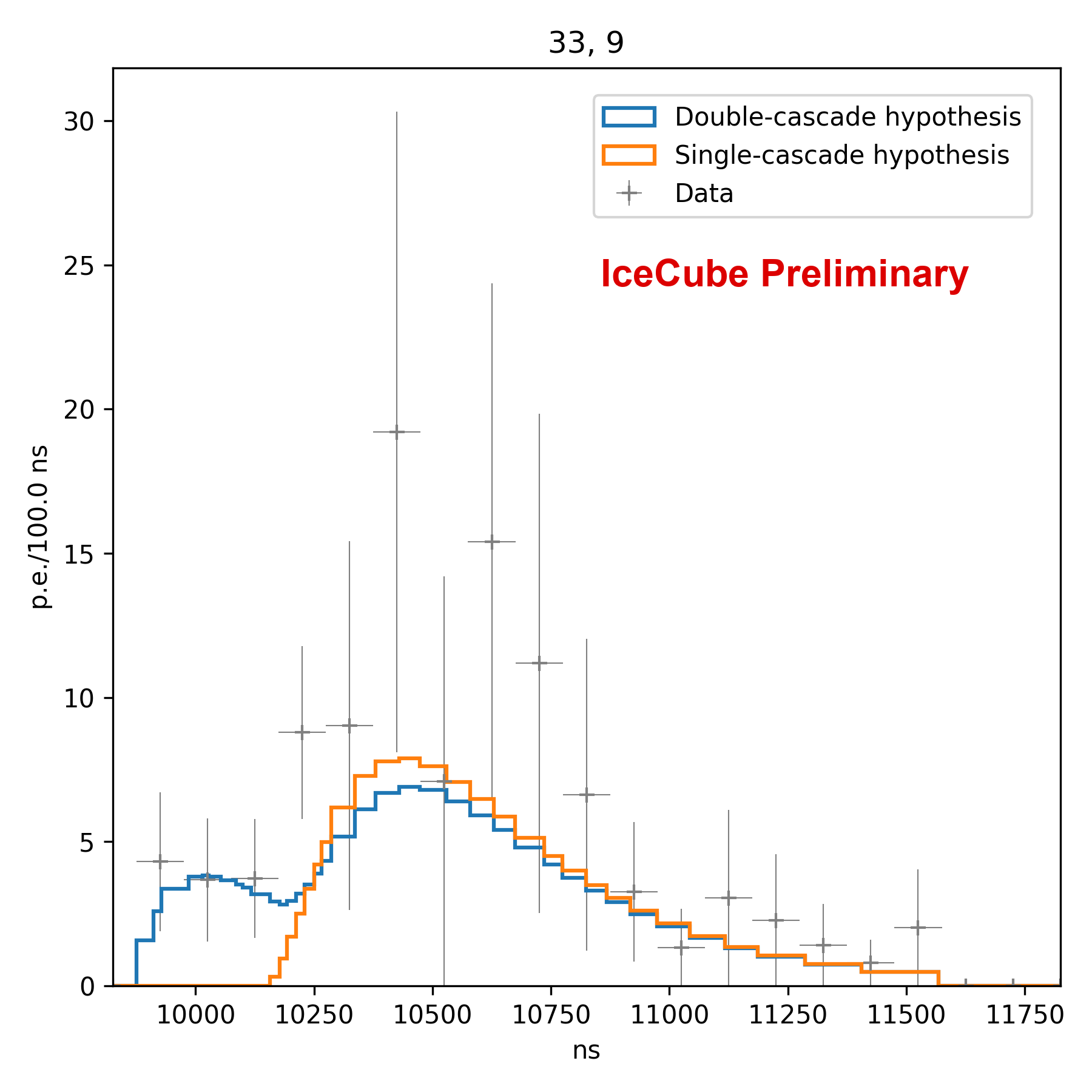}
    \par\small (a) String 33, DOM 9
  \end{minipage}\hspace{0.025\linewidth}
  \begin{minipage}[t]{0.42\linewidth}
    \centering
    \includegraphics[width=\linewidth]{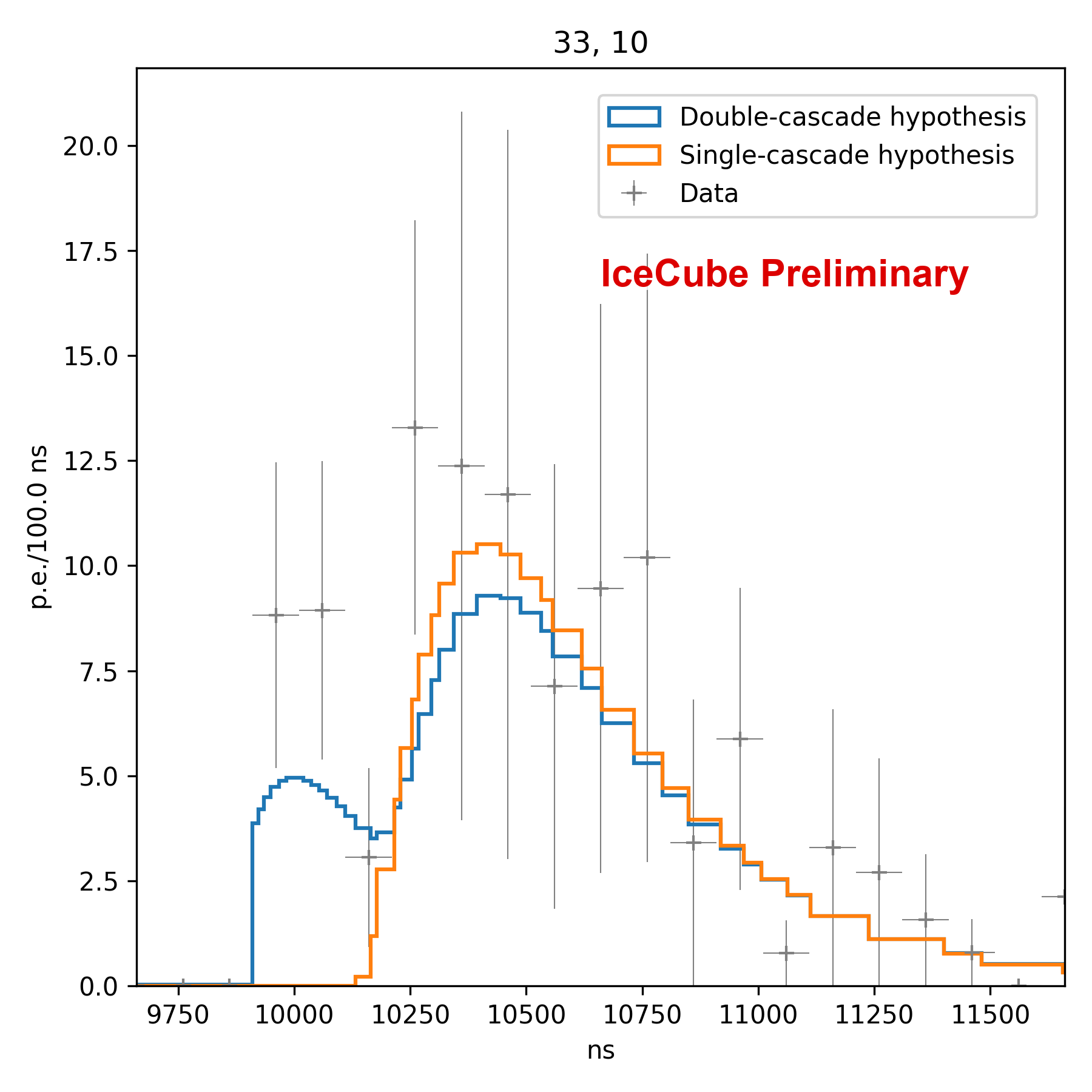}
    \par\small (b) String 33, DOM 10
  \end{minipage}
  \par\smallskip
  \begin{minipage}[t]{0.42\linewidth}
    \centering
    \includegraphics[width=\linewidth]{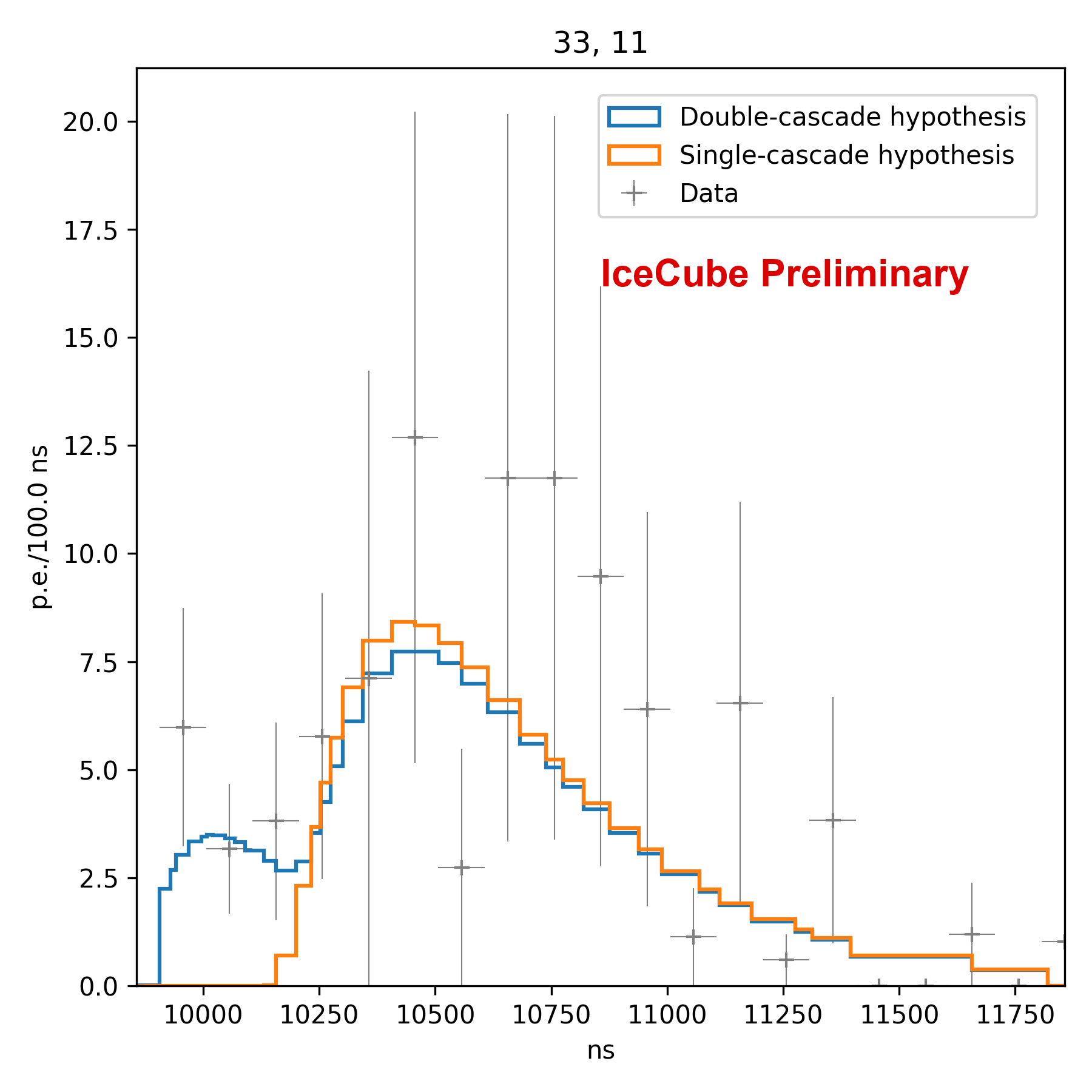}
    \par\small (c) String 33, DOM 11
  \end{minipage}\hspace{0.025\linewidth}
  \begin{minipage}[t]{0.42\linewidth}
    \centering
    \includegraphics[width=\linewidth]{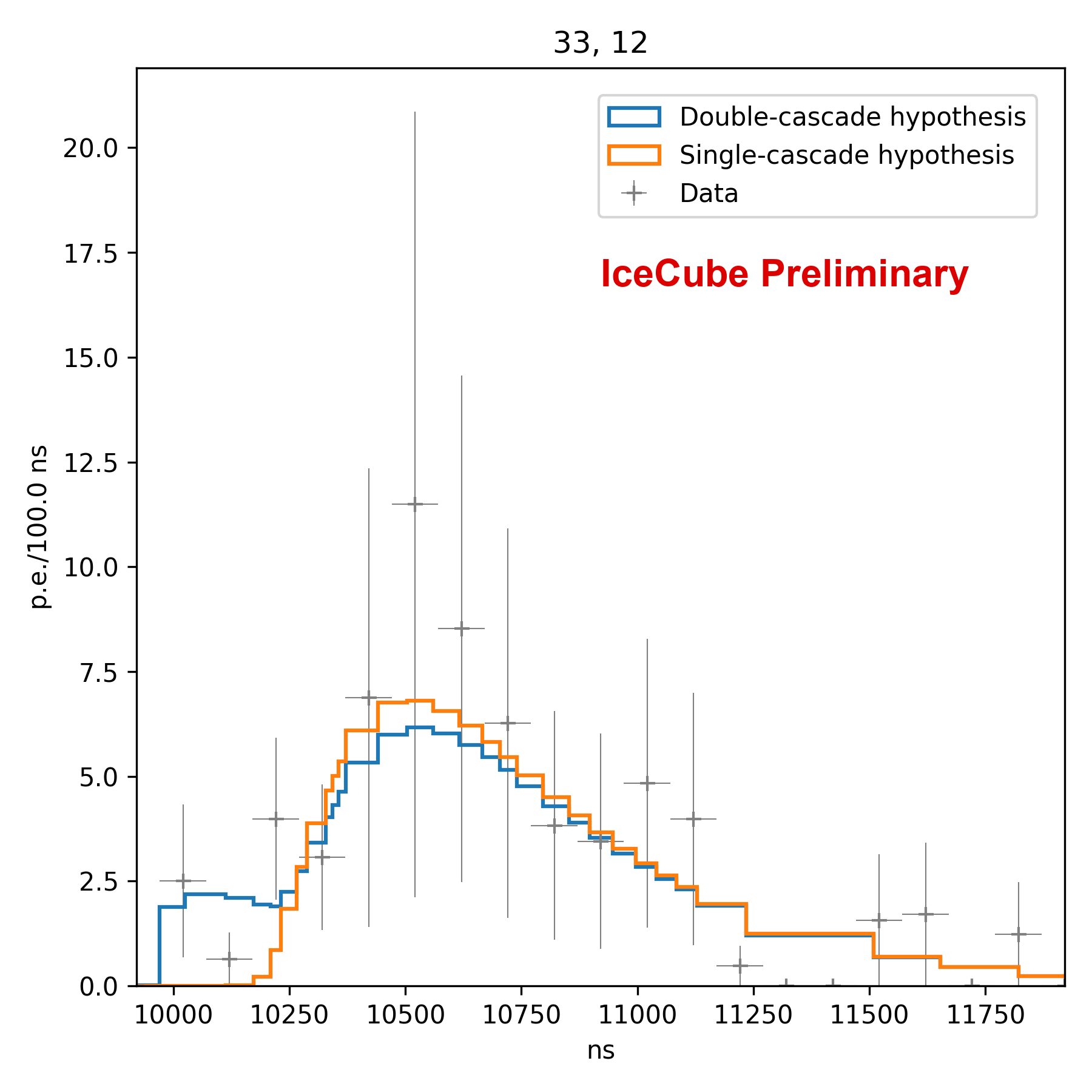}
    \par\small (d) String 33, DOM 12
  \end{minipage}
  \caption{Waveform comparisons for the highest-energy candidate
at DOMs (a) 9, (b) 10, (c) 11, and (d) 12 on string 33.
Recorded charge versus time (gray points) is compared with
predictions of the fitted double-cascade (blue) and
single-cascade (orange) hypotheses.
The double-cascade prediction better describes the observed
early-light component. Taupede gives
$E_1=\SI{31.0}{TeV}$, $E_2=\SI{758.2}{TeV}$, and
$L_\tau\simeq\SI{41}{m}$; the BDT1 and BDT2 scores are
0.97 and 0.96, respectively.
The distances $(d_1,d_2)$ from each DOM to the reconstructed
first- and second-cascade vertices, in meters, are
$(70.5,108.9)$, $(68.1,108.2)$, $(69.8,110.2)$, and
$(75.5,114.6)$ for panels (a)--(d), respectively.}
  \label{fig:candidate-waveforms}
\end{figure}

Two of the candidates had previously been identified as double cascades or
tau-neutrino candidates in other IceCube analyses
\cite{Abbasi2022TauCandidates,Abbasi2024SevenTau,Basu2025MESEFlavor,PRL2026}.
One of the other four was observed in the medium-energy starting-event (MESE) \nutau analysis, but it was classified as a single cascade and thus excluded from the MESE \nutau sample.  
Figure~\ref{fig:candidate-waveforms} compares the recorded charge
with the single- and double-cascade predictions at four DOMs on
string 33 for the highest-energy candidate, which is unique to
this analysis. This event has reconstructed cascade energies of
31.0\,TeV and 758.2\,TeV, a decay length of \SI{41}{m}, and BDT scores
of 0.97 and 0.96. The double-cascade prediction better describes
the observed early-light component. All but one of the six candidate
events show this preference for the double-cascade reconstruction.

\section{Flavor measurement}
\label{sec:flavor}

The flavor composition is measured with a binned likelihood fit that combines
the double-cascade sample with the track and single-cascade samples of the
Combined Fit, IceCube's joint spectral analysis of tracks and single cascades
\cite{Abbasi2026CombinedFit} summarized in Table~\ref{tab:samples}.
The track sample is the northern-sky muon-neutrino selection derived from the
published 9.5-year sample \cite{Abbasi2022NorthernTracks}, excluding data
from the 59-string configuration ($8.2$ years of livetime). The single-cascade
sample contains 14,142 events in $10.5$ years of livetime~\cite{Abbasi2026CombinedFit}. Of these, 13,702 enter the fit; the remaining 440 lie below
the Monopod-energy threshold of $10^{2.6}\,\mathrm{GeV}$
(Table~\ref{tab:samples}).
Events shared by the track and cascade selections are removed from the track sample. All
samples are fitted in reconstructed energy and zenith. 

\begin{figure}[!htb]
  \centering
  \includegraphics[width=0.66\linewidth]{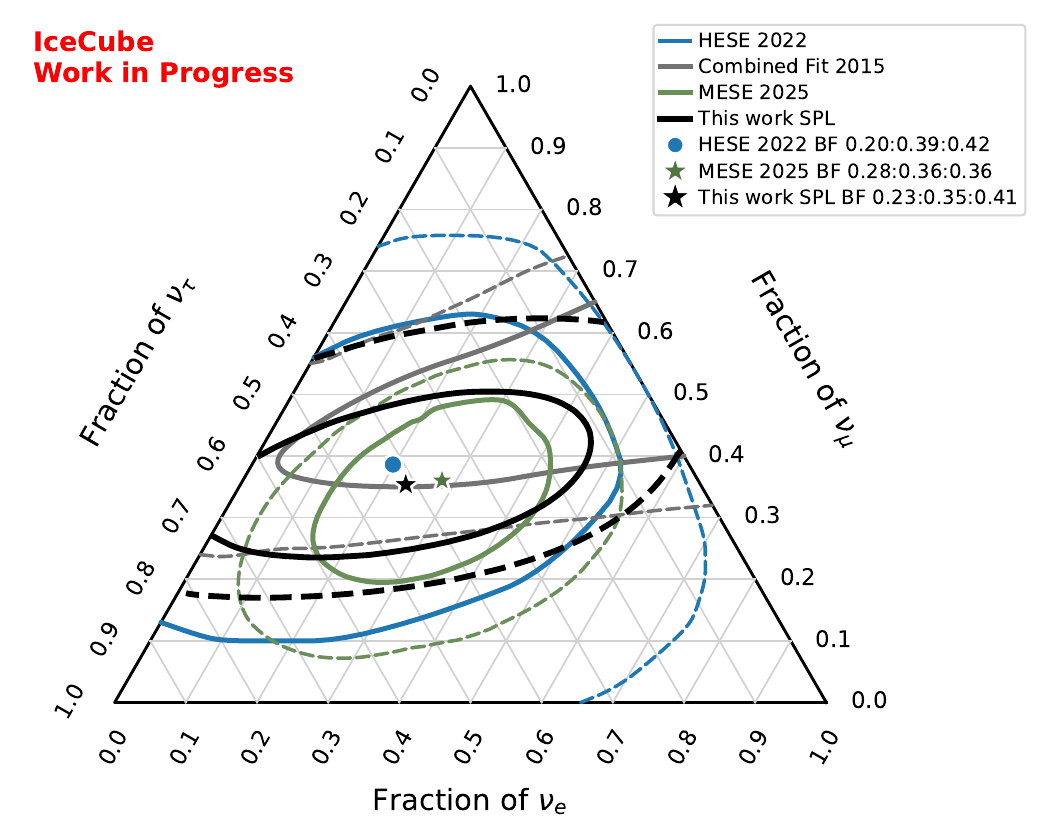}
  \caption{Preliminary flavor composition at Earth under the SPL hypothesis.
  The black star marks the best fit $(0.23:0.35:0.41)_\oplus$; black solid
  and dashed curves show nominal 68\% and 95\% two-parameter
  profile-likelihood contours. Earlier IceCube regions are approximate
  digitizations shown for comparison.}
  \label{fig:flavor-triangle}
\end{figure}

\begin{table}[htbp]
  \centering
  \small
  \begin{tabular}{@{}lccc@{}}
    \toprule
    Sample & Livetime [yr] & Energy fit range [TeV]
           & Events in fit \\
    \midrule
    Tracks          & 8.2  & $0.316$--$10^4$ & $542\,084$ \\
    Single cascades & 10.5 & $0.398$--$10^4$ & $13\,702$ \\
    Double cascades & 13   & $31.6$--$10^4$  & $6$ \\
    \bottomrule
  \end{tabular}
  \caption{Samples used in the flavor fit. Livetimes and energy
  bounds are rounded. Event counts refer to the fitted
  reconstructed-energy and zenith ranges, after quality
  requirements and overlap removal.
  The energy observable is a reconstructed muon-energy proxy
  for tracks and the Monopod reconstructed energy for both
  cascade samples.}
  \label{tab:samples}
\end{table}

The fit uses the NNMFit framework to forward-fold simulated astrophysical
neutrinos, conventional and prompt atmospheric neutrinos, and atmospheric
muons into expected bin counts. The SAY likelihood accounts for the finite
statistics of the weighted simulation \cite{ArguellesSchneiderYuan2019SAY}.
The astrophysical flux
normalization $\Phi$ and spectral parameters are fitted together with the flavor
ratios relative to muon flavor,
\begin{equation}
  r_e=\frac{\Phi_e}{\Phi_\mu},\quad
  r_\tau=\frac{\Phi_\tau}{\Phi_\mu},\qquad
  (f_e,f_\mu,f_\tau)=\frac{(r_e,1,r_\tau)}{1+r_e+r_\tau}.
  \label{eq:flavor-fractions}
\end{equation}
The ratios are energy independent, and all flavors share the same spectral
shape.
Following the Combined Fit~\cite{Abbasi2026CombinedFit}, the nuisance
parameters include atmospheric-neutrino and muon normalizations,
cosmic-ray uncertainties, and hadron-production uncertainties.
The atmospheric-neutrino fluxes are calculated using
MCEq~\cite{Fedynitch2015MCEq}, with the H4a cosmic-ray
model~\cite{Gaisser2012H4a} and the SIBYLL~2.3c
hadronic-interaction model~\cite{Riehn2018Sibyll23c}.
Cosmic-ray uncertainties include interpolation between the H4a
and GST predictions~\cite{Gaisser2013GST}, while hadron-production
uncertainties follow the parameterization of
Barr et al.~\cite{Barr2006}. The suppression of
down-going atmospheric neutrinos accompanied by muons from the same air shower (atmospheric self-veto)
\cite{Gaisser2014SelfVeto,ArguellesDelgado2018PassingFractions} is described with an updated model~\cite{Rechav2025SelfVeto}. Five detector parameters (DOM efficiency, bulk-ice
absorption and scattering, and two hole-ice parameters) are propagated to all
samples with a SnowStorm gradient \cite{Aartsen2019SnowStorm}. All nuisance
parameters are profiled.
Figure~\ref{fig:flavor-triangle} shows the measured flavor composition under
the SPL hypothesis together with previous IceCube measurements,
HESE~\cite{Abbasi2022TauCandidates}, the 2015 combined
analysis~\cite{Aartsen2015CombinedFit} and the SPL result from
MESE~\cite{Basu2025MESEFlavor}.
The preliminary SPL best-fit flavor composition is
$(f_e:f_\mu:f_\tau)_\oplus=(0.23:0.35:0.41)$,
consistent with previous IceCube measurements.

\section{Summary}
\label{sec:summary}

We presented preliminary results on the diffuse astrophysical neutrino flavor
composition using $13$ years of IceCube cascade data. With an updated ice model and reconstructions, we select double
cascades with an expected \nutau purity of about 90\% and a $1\sigma$
decay-length resolution of about \SI{2}{m}. Six candidates are found in $13$
years of IceCube cascade data, two of them previously identified by IceCube as tau
candidates.
Compared with the expected non-$\nutau$ background, the six events correspond to approximately
  $3.9\sigma$ against the no-astrophysical-$\nutau$ hypothesis in a simple counting test that does
  not include fit-parameter uncertainties.
The highest-energy candidate is unique to this analysis, with reconstructed cascade
energies of 31.0 and 758.2\,TeV, a decay length of \SI{41}{m}, and BDT scores
of 0.97 and 0.96. Its waveforms favor the double-cascade hypothesis.
Combined with tracks and single cascades, double cascades yield the preliminary SPL flavor
composition $(0.23:0.35:0.41)_\oplus$ at Earth, consistent with previous
IceCube measurements. The BPL flavor-composition results are being finalized.

\FloatBarrier
\bibliographystyle{JHEP-notitles}
\bibliography{references}

\end{document}